\documentclass[journal]{IEEEtran}
\usepackage{amsmath,amssymb,amsthm,graphicx,booktabs,cite,flushend}
\usepackage[T1]{fontenc}
\usepackage[expansion=false]{microtype}
\usepackage[colorlinks=true,citecolor=blue,linkcolor=blue,urlcolor=blue]{hyperref}
\newtheorem{theorem}{Theorem}
\newtheorem{proposition}{Proposition}
\newtheorem{corollary}{Corollary}
\newcommand{\E}{\mathbb E}\newcommand{\Prb}{\mathbb P}
\title{Outage and Diversity Analysis of Time-Reversal NOMA With Receive Diversity and Residual Intersymbol Interference}

\author{Mahmoud~Aldababsa and Khalid~Yahya}

\begin{document}\maketitle
\begin{abstract}
This paper develops a unified outage analysis for downlink time-reversal nonorthogonal multiple access with multiantenna receivers over frequency-selective Nakagami fading channels. Both interference-free and residual-intersymbol-interference regimes are examined under a common normalized receiver model. For transmission without sampled intersymbol interference, exact ordered-user outage expressions and asymptotic diversity characteristics are derived. For residual interference, a statistical decomposition preserves the dependence between useful channel energy and autocorrelation sidelobe power, yielding an exact conditional outage representation and decoding-feasibility conditions. For two-tap Rayleigh channels, the normalized interference distribution is obtained for arbitrary receive-antenna counts, enabling closed-form outage floors, a scalar outage integral, and a finite expression at the critical decoding boundary. The asymptotic analysis establishes that eliminating an outage floor does not necessarily restore interference-free diversity. Two-user power allocation further reveals reliability tradeoffs and possible reversals in outage ordering. Independent channel simulations corroborate the analytical predictions within their statistical resolution and demonstrate how receive diversity, symbol spacing, and cancellation strategy jointly determine reliability.
\end{abstract}


\section{Introduction}
\IEEEPARstart{T}{he} continuing demand for efficient spectrum utilization and reliable wireless connectivity has motivated extensive investigation of multiple-access transmission and diversity reception. Power-domain nonorthogonal multiple access (NOMA) allows multiple users to share the same transmission resources through superposition coding (SC) and successive interference cancellation (SIC) \cite{ding2014,aldababsa2018}. Its performance depends critically on the interplay among channel conditions, power allocation, and the decoding requirements of the superposed messages. Receive diversity can improve reliability by combining independently faded observations. In frequency-selective channels, however, collecting multipath energy also requires effective management of temporal interference, making the receiver structure central to the resulting outage performance.

Time reversal (TR) offers a channel-matched mechanism for exploiting resolvable multipath components \cite{han2012,chen2013,lei2019}. Conjugate reversal of the channel impulse response produces an autocorrelation response with a pronounced central peak, enabling the concentration of useful energy at the symbol-decision sample. Receiver-side implementation extends naturally to multiantenna reception by combining the filtered observations across antennas. The resulting spatial-temporal matched filter combines signal energy without requiring transmitter-side channel-dependent waveform precoding. Its temporal focusing is nevertheless imperfect: noncentral autocorrelation coefficients remain and generate intersymbol interference (ISI) when neighboring transmitted symbols contribute to the decision samples. Consequently, a rigorous reliability assessment must account for both the focusing peak and the residual sidelobes, rather than characterize reception through accumulated channel energy alone.

The integration of TR and NOMA has been examined through receiver design, filter optimization, and application-specific performance analysis. Lei \emph{et al.} \cite{lei2023} investigated uplink TR--NOMA with user-specific filtering at the base station (BS) and joint optimization of receive filters and transmit powers. Wang \emph{et al.} \cite{wang2026} addressed preprocessing-filter design through a minorization--maximization approach. These optimization-oriented studies establish the relevance of filter structure and power control to TR--NOMA performance while addressing design objectives different from the fixed-receiver outage problem considered here.
For downlink reception, Naser \emph{et al.} \cite{naser2025} developed a receiver-side TR--NOMA architecture and derived approximate pairwise-error expressions and associated bit-error bounds. Their signal model separates interference at the central decision sample from neighboring-symbol interference, and their tractable error analysis employs sufficiently large symbol spacing to render the latter insignificant. The study also identifies the influence of user ordering and channel-tap count on diversity. In an underwater acoustic setting, Esmaiel \emph{et al.} \cite{esmaiel2020} combined passive TR, multiantenna reception, NOMA, and wireless information and power transfer, and evaluated outage and error performance. Receiver-side TR--NOMA, multiantenna autocorrelation reception, and their basic reliability benefits therefore provide established foundations for the present analysis.

Despite advances in TR--NOMA receiver design, accurate outage analysis requires joint consideration of useful channel energy, residual autocorrelation sidelobes, and SIC feasibility. Since the focusing gain and sidelobe power originate from the same channel realization, neglecting their statistical dependence can distort outage predictions and conclusions regarding high signal-to-noise ratio (SNR) behavior. Furthermore, channel-energy ordering does not guarantee reliability ordering, and eliminating an outage floor does not necessarily restore interference-free diversity. These considerations motivate a unified outage framework for downlink TR--NOMA with multiantenna receivers that preserves the energy--interference dependence, incorporates all required SIC stages, and identifies the conditions governing outage floors and diversity recovery under clearly specified rate and power conventions.

The main contributions of this paper are summarized as follows.
\begin{itemize}
    \item We formulate a jointly normalized spatial-temporal TR receiver and derive its focusing gain, sampled autocorrelation sidelobes, and filtered-noise variance. We incorporate every required SIC stage and reduce ordered-user decoding success to a common decoding-margin condition.

    \item We derive exact ordered-user outage expressions for interference-free transmission over independent equal-scale Nakagami fading channels. We obtain finite expansions for integer aggregate fading shape and explicit high-SNR coefficients that characterize the effects of user rank, receive-antenna count, and channel-tap count.

    \item We develop an exact conditional outage representation for residual-ISI transmission using a radial--shape decomposition. This formulation preserves the statistical dependence between useful channel energy and dimensional sidelobe power, enabling the characterization of outage floors and sufficient conditions for retaining ordered-energy diversity.

    \item We derive the normalized sidelobe distribution for two-tap Rayleigh channels with arbitrary receive-antenna counts. We obtain closed-form outage floors, a one-dimensional outage integral, and a finite incomplete-Gamma expression at the critical decoding boundary. We further establish the critical diversity order and its asymptotic coefficient, demonstrating that eliminating an outage floor does not necessarily restore full diversity.

    \item We characterize the two-user power allocation that minimizes stronger-user outage under central-symbol SIC and fixed decoding thresholds. We assess the resulting reliability tradeoff between users and explain outage-ordering reversals. Independent channel simulations validate the analytical predictions within their statistical resolution across different symbol spacings, fading parameters, cancellation conventions, and power-normalization conditions.
\end{itemize}
The interference-free results provide a reference for assessing residual-ISI effects. All outage expressions apply to the prescribed signal-to-interference-plus-noise ratio (SINR) threshold event under the stated channel and receiver assumptions.

The remainder of this paper is organized as follows. Section~II introduces the transmission, channel, and receiver models and defines the outage event. Section~III analyzes interference-free operation. Section~IV develops the residual-ISI framework, the two-tap specialization, and the power-allocation results. Section~V presents numerical comparisons and independent simulation checks. Section~VI concludes the paper. 

\emph{Notation:} $(\cdot)^*$ denotes complex conjugation, $*$ denotes convolution, and $\mathbf{1}_{\mathcal A}$ denotes the indicator of event $\mathcal A$. The lower and upper incomplete Gamma functions are denoted by $\gamma(a,x)$ and $\Gamma(a,x)$, respectively, and $\mathcal I_x(a,b)$ denotes the regularized incomplete beta function. The notation $f(\rho)\sim g(\rho)$ means that $f(\rho)/g(\rho)\to1$ as $\rho\to\infty$.

\section{System Model}
\subsection{Network, Channel Statistics, and User Ordering}
Consider a downlink system comprising a single-antenna BS and $L$ users, each equipped with $N_r$ receive antennas. The BS simultaneously transmits the users' data streams through power-domain superposition, and each user performs receiver-side TR filtering followed by SIC. Channels remain constant within a transmission block, and channel estimation, timing synchronization, and user-order feedback are assumed accurate. Filtering operates on interior samples of sufficiently long guarded blocks, so finite-packet boundary effects are excluded.

Let $h_{u,r}[k]$ denote tap $k$ of the channel from the BS to antenna $r$ of unordered user $u$, with $0\leq k<K$, $1\leq r\leq N_r$, and $1\leq u\leq L$. Write
\begin{equation}
h_{u,r}[k]=\sqrt{X_{u,r,k}}\,e^{\mathrm i\phi_{u,r,k}},
\label{eq:channel}
\end{equation}
where $\phi_{u,r,k}$ is uniform on $[0,2\pi)$ and
\begin{equation}
f_X(x)=\frac{x^{m-1}e^{-x/\theta}}{\Gamma(m)\theta^m},
\quad x>0,\quad \theta=\frac{\Omega}{m}.
\label{eq:tap_pdf}
\end{equation}
Here $m\geq1/2$ is the Nakagami shape parameter and $\Omega=\E[X]$ is the average power per tap \cite{simon2005}. All antenna-tap powers and phases are mutually independent across users. The equal-scale assumption represents a uniform average power-delay profile; it is required for the radial-shape independence used subsequently. Identical unordered-user statistics represent a statistically homogeneous user group and enable the binomial order-statistic expressions \cite{david2003}.

Define $M=N_rK$, $\nu=mM$, and the unordered combined energy
\begin{equation}
\widetilde G_u=\sum_{r=1}^{N_r}\sum_{k=0}^{K-1}X_{u,r,k}.
\label{eq:energy}
\end{equation}
A permutation $\pi$ sorts these energies as $G_l=\widetilde G_{\pi(l)}$, with $G_1\leq\cdots\leq G_L$. The notation $h_{l,r}$ subsequently refers to the complete channel of selected user $\pi(l)$. Its channel shape is retained when sorting; energies and shapes are not reordered separately. Fixed power fractions satisfy
\begin{equation}
a_1\geq\cdots\geq a_L>0,\qquad \sum_{i=1}^{L}a_i=1.
\label{eq:power}
\end{equation}
The BS requires the user-order index for power assignment, while the complete impulse response is required locally at each receiver for TR filtering. Power-domain assignment and sequential SIC follow standard NOMA principles \cite{ALDABABSA2023154569, ALDABABSA2023154698, ALDABABSA2021153523, ALDABABSA2023154685}.

\subsection{Superposition Transmission and Symbol Spacing}
Let $x_i[t]$ be independent, zero-mean symbols satisfying $\E[|x_i[t]|^2]=1$. For integer spacing $D\geq1$, define
\begin{equation}
x_i^{(D)}[n]=\sum_{t\in\mathbb Z}x_i[t]\delta[n-tD].
\end{equation}
The transmitted sequence is
\begin{equation}
s[n]=\sqrt P\sum_{i=1}^{L}\sqrt{a_i}\,x_i^{(D)}[n],
\label{eq:tx}
\end{equation}
where $P$ is the active-symbol energy scale. Antenna $r$ of user $l$ observes
\begin{equation}
y_{l,r}[n]=\sum_{k=0}^{K-1}h_{l,r}[k]s[n-k]+w_{l,r}[n],
\label{eq:rx}
\end{equation}
with $w_{l,r}[n]\sim\mathcal{CN}(0,\sigma^2)$, independent across antennas and samples. Increasing $D$ suppresses overlap among sampled TR sidelobes, as is consistent with symbol-spacing considerations in wideband TR transmission \cite{han2012,chen2013,lei2019}.

\subsection{Normalized Spatial-Temporal TR Receiver}
Each receive antenna applies the filter
\begin{equation}
g_{l,r}[k]=\frac{h_{l,r}^*[K-1-k]}{\sqrt{G_l}},\quad 0\leq k<K,
\label{eq:filter}
\end{equation}
and the antenna outputs are summed:
\begin{align}
z_l[n]&=\sum_{r=1}^{N_r}(g_{l,r}*y_{l,r})[n]\\
&=(c_l*s)[n]+\eta_l[n].
\end{align}
The aggregate response and filtered noise are
\begin{align}
c_l[n]&=\sum_{r=1}^{N_r}(h_{l,r}*g_{l,r})[n],\\
\eta_l[n]&=\sum_{r=1}^{N_r}(g_{l,r}*w_{l,r})[n].
\end{align}
Receiver-side TR filtering has been investigated for downlink NOMA in \cite{naser2025}; the present model specifies a common energy normalization across all receive antennas. This yields
\begin{equation}
c_l[K-1]=\frac{1}{\sqrt{G_l}}\sum_{r,k}|h_{l,r}[k]|^2
=\sqrt{G_l}.
\label{eq:peak}
\end{equation}
Since $\sum_r\|g_{l,r}\|^2=1$, the decision-sample noise variance is
\begin{equation}
\E[|\eta_l[n]|^2\mid\{h_{l,r}\}]=\sigma^2.
\label{eq:noise}
\end{equation}
Temporal filtering can correlate noise across decision samples, although \eqref{eq:noise} remains valid for the single-sample SINR criterion.

For lag $d\in\{1,\ldots,K-1\}$, define the aggregate autocorrelation
\begin{equation}
R_l[d]=\sum_{r=1}^{N_r}\sum_{k=d}^{K-1}
h_{l,r}[k]h_{l,r}^*[k-d].
\label{eq:autocorrelation}
\end{equation}
The sidelobes at opposite lags have equal squared magnitude. With $Q=\lfloor(K-1)/D\rfloor$, their sampled total power is
\begin{align}
B_l(D)&=\sum_{q\neq0}|c_l[K-1+qD]|^2\\
&=\frac{2}{G_l}\sum_{q=1}^{Q}|R_l[qD]|^2,
\quad \psi_l(D)=\frac{B_l(D)}{G_l}.
\label{eq:sampled_isi}
\end{align}
The autocorrelations in \eqref{eq:autocorrelation} are summed coherently over antennas before their magnitudes are squared. Independently summing per-antenna sidelobe powers would therefore describe a different receiver.

Let $\zeta_l[t]=z_l[tD+K-1]$ denote the sampled receiver output. Then
\begin{align}
\zeta_l[t]={}&\sqrt{PG_l}\sum_i\sqrt{a_i}x_i[t]\nonumber\\
&+\sqrt P\sum_{q\neq0}c_l[K-1+qD]
\sum_i\sqrt{a_i}x_i[t-q]\nonumber\\
&+\eta_l[tD+K-1].
\label{eq:sample}
\end{align}
The first term contains the desired and same-time superposed layers; the second contains neighboring-symbol interference.

\subsection{SIC Operation, SINR, and Outage Event}
Ordered user $l$ sequentially decodes layers $j=1,\ldots,l$. The baseline receiver cancels the correctly decoded central-symbol contribution of each previous layer. Neighboring symbols of those layers remain in the ISI term. Let
\begin{equation}
I_j=\sum_{i=j+1}^{L}a_i,\qquad \rho=\frac{P}{\sigma^2}.
\end{equation}
Conditioned on the channel and successful previous stages, the desired power, same-time uncanceled-layer power, and neighboring-symbol power are $Pa_jG_l$, $PI_jG_l$, and $PB_l$, respectively. Independence and zero symbol means eliminate their cross terms in the second-moment SINR. Consequently,
\begin{equation}
\gamma_{j\to l}=\frac{a_j\rho G_l}{(I_j+\psi_l)\rho G_l+1}.
\label{eq:sinr}
\end{equation}
The adopted outage metric is the threshold probability associated with \eqref{eq:sinr}; it describes a symbolwise detector with ideal gating of correctly decoded preceding SIC stages. Its second-moment definition does not require finite-alphabet ISI to be Gaussian. Nevertheless, it is a prescribed threshold event, rather than a coded block-error probability or the information-theoretic outage of a channel with memory. The conventional NOMA feasibility approach motivates this criterion \cite{ding2014}; receiver-specific error analysis is a separate task \cite{naser2025}.

For target thresholds $\tau_j>0$, define
\begin{equation}
\mathcal S_l=\bigcap_{j=1}^{l}\{\gamma_{j\to l}\geq\tau_j\},
\qquad P_{o,l}=1-\Prb(\mathcal S_l).
\label{eq:outage_event}
\end{equation}
Every intermediate layer has its own interference fraction $I_j$. Hence, evaluating only the own-layer SINR would not in general recover \eqref{eq:outage_event}. Introduce the common decoding margin
\begin{equation}
C_l=\min_{1\leq j\leq l}
\left\{\frac{a_j}{\tau_j}-I_j\right\}.
\label{eq:C}
\end{equation}
Rearranging every decoding inequality yields the equivalent joint condition
\begin{equation}
\mathcal S_l=\left\{\psi_l<C_l,\quad
G_l\geq\frac{1}{\rho(C_l-\psi_l)}\right\}.
\label{eq:joint_success}
\end{equation}
This equivalence is the basis of both subsequent analyses.

For a nominal target $r_j$ in bits per sampling interval, we adopt the scalar rate-to-SINR criterion $\tau_j=2^{Dr_j}-1$. This mapping is a design convention for the threshold detector; it does not assert the exact coded capacity of the ISI channel. Fixed thresholds across different $D$ therefore correspond to different net rates. Furthermore, average transmitted energy per sample is $P/D$ under zero insertion. Equal-active-energy and equal-average-power comparisons must consequently be distinguished. The numerical study specifies these conventions for each comparison.

\section{Part I: Interference-Free Outage Analysis}
\subsection{Combined-Energy Distribution and User Order Statistics}
Interference-free operation in this section refers to the absence of sampled ISI; uncanceled same-time NOMA layers remain in the SIC-stage denominator. When $D\geq K$, the sampled noncentral response coefficients vanish, so $B_l=\psi_l=0$. By summation of independent equal-scale Gamma variables \cite{simon2005}, $\widetilde G_u$ has probability density function (PDF) and cumulative distribution function (CDF)
\begin{align}
f_G(x)&=\frac{x^{\nu-1}e^{-x/\theta}}{\Gamma(\nu)\theta^\nu},\quad x>0,\\
F(x)&=\frac{\gamma(\nu,x/\theta)}{\Gamma(\nu)}.
\label{eq:unordered_cdf}
\end{align}
The ordered-user CDF is \cite{david2003}
\begin{align}
F_l(x)&=\sum_{q=l}^{L}\binom LqF(x)^q[1-F(x)]^{L-q}\\
&=\mathcal I_{F(x)}(l,L-l+1),
\label{eq:ordered_cdf}
\end{align}
and its density is
\begin{equation}
f_l(x)=\frac{L!}{(l-1)!(L-l)!}F(x)^{l-1}
[1-F(x)]^{L-l}f_G(x).
\label{eq:ordered_pdf}
\end{equation}
The binomial representation follows because $G_l\leq x$ is equivalent to at least $l$ unordered energies being no greater than $x$.

\subsection{Exact Outage and Finite Integer-Shape Expansion}
\begin{theorem}[Interference-free ordered-user outage]
For $D\geq K$, $P_{o,l}^{(0)}=1$ when $C_l\leq0$. For $C_l>0$,
\begin{equation}
P_{o,l}^{(0)}=\sum_{q=l}^{L}\binom Lq
F(t_l)^q[1-F(t_l)]^{L-q},
\quad t_l=\frac{1}{\rho C_l}.
\label{eq:free}
\end{equation}
The expression holds for arbitrary $m\geq1/2$ through \eqref{eq:unordered_cdf}.
\end{theorem}
\begin{proof}
For $\psi_l=0$, each stage requires $\rho G_l(a_j/\tau_j-I_j)\geq1$. A nonpositive margin makes that stage infeasible at finite SNR. Otherwise, the largest required energy threshold equals $1/(\rho C_l)$. Applying \eqref{eq:ordered_cdf} at this threshold proves \eqref{eq:free}.
\end{proof}

For a positive integer $\nu$, the identities in
\cite[Eqs.~(8.4.9) and (8.4.11)]{dlmf} yield
\begin{equation}
F(x)=1-e^{-x/\theta}E_{\nu-1}(x/\theta),\quad
E_{\nu-1}(z)=\sum_{n=0}^{\nu-1}\frac{z^n}{n!},
\end{equation}
where $x\geq0$ and $\theta>0$.
Let $b_{r,n}$ denote the coefficient of $z^n$ in $E_{\nu-1}(z)^r$, with $b_{0,0}=1$, and put $\xi_l=1/(\rho\theta C_l)$. Then the entirely finite expansion is
\begin{align}
P_{o,l}^{(0)}={}&\sum_{q=l}^{L}\binom Lq
\sum_{v=0}^{q}(-1)^v\binom qv e^{-r\xi_l}\nonumber\\
&\times\sum_{n=0}^{r(\nu-1)}b_{r,n}\xi_l^n,
\qquad r=L-q+v.
\label{eq:finite_free}
\end{align}
This follows by expanding $[1-e^{-\xi_l}E_{\nu-1}(\xi_l)]^q$. Equation~\eqref{eq:free} is numerically preferable when cancellation among terms of \eqref{eq:finite_free} becomes substantial.

\subsection{High-SNR Asymptotics and Diversity}
Define the diversity order as
\begin{equation}
d_l=-\lim_{\rho\to\infty}\frac{\log P_{o,l}(\rho)}{\log\rho},
\end{equation}
whenever the limit exists.
\begin{corollary}[Interference-free asymptotic outage]
For a fixed positive decoding margin,
\begin{equation}
P_{o,l}^{(0)}\sim\frac{\binom Ll}
{[\Gamma(\nu+1)]^l(\rho\theta C_l)^{l\nu}},
\qquad d_l=l\nu=lmN_rK.
\label{eq:free_asymptotic}
\end{equation}
\end{corollary}
\begin{proof}
Using the series expansion in \cite[Eq.~(8.7.3)]{dlmf} and the identity $\gamma(\nu,z)=\Gamma(\nu)-\Gamma(\nu,z)$, we obtain $F(x)\sim(x/\theta)^\nu/\Gamma(\nu+1)$ as $x\to0^+$. Since $F(x)\to0$, the term $q=l$ dominates the sum in \eqref{eq:ordered_cdf}, yielding $F_l(x)\sim\binom{L}{l}[F(x)]^l$. Substituting $x=t_l=1/(\rho C_l)$, with fixed $C_l>0$, and letting $\rho\to\infty$ establishes \eqref{eq:free_asymptotic}.
\end{proof}
The factors $m$, $N_r$, $K$, and $l$ quantify the aggregate fading shape and order-statistic effect under the stated independent equal-scale model. For $K=1$, the normalized TR receiver becomes spatial maximal-ratio combining (MRC) and $d_l=lmN_r$. For $K>1$, temporal diversity requires independently faded resolvable taps, while interference-free sampling requires the corresponding spacing overhead.

\section{Part II: Outage Analysis With Residual ISI}
\subsection{Radial-Shape Decomposition}
For $D<K$, define
\begin{equation}
v_{u,r}[k]=\frac{h_{u,r}[k]}{\sqrt{\widetilde G_u}},
\qquad \sum_{r,k}|v_{u,r}[k]|^2=1.
\end{equation}
Flattening the antenna-tap indices into $b=1,\ldots,M$, let $p_b=X_b/\widetilde G$. The normalized powers follow a Dirichlet distribution \cite{ng2011} with density
\begin{equation}
f_{\boldsymbol p}(\boldsymbol p)=\frac{\Gamma(Mm)}{[\Gamma(m)]^M}
\prod_{b=1}^{M}p_b^{m-1},\qquad \boldsymbol p\in\Delta_{M-1},
\label{eq:dirichlet}
\end{equation}
where $\Delta_{M-1}=\{p_b>0:\sum_b p_b=1\}$. The phases remain independent and uniform. Moreover, $\widetilde G$ is independent of the complete normalized shape $v$. Appendix~A derives this factorization and its preservation under energy-based user selection.

The normalized residual-ISI functional is
\begin{equation}
\psi(v;D)=2\sum_{q=1}^{Q}
\left|\sum_{r=1}^{N_r}\sum_{k=qD}^{K-1}
v_r[k]v_r^*[k-qD]\right|^2.
\label{eq:shape}
\end{equation}
Equations~\eqref{eq:sampled_isi} and \eqref{eq:shape} imply $B=G\psi$. Independence of $G$ and $\psi$ therefore does not imply independence of $G$ and the dimensional sidelobe power $B$. In fact, for an unordered user,
\begin{equation}
\operatorname{Cov}(G,B)=\operatorname{Var}(G)\E[\psi]>0
\end{equation}
whenever the sidelobe mean is positive. This dependence is retained in the outage derivation.

\subsection{Exact Ordered-User Outage Representation}
\begin{theorem}[Residual-ISI outage]
For the receiver in \eqref{eq:filter} and the SIC rule in \eqref{eq:sinr}, $P_{o,l}^{\mathrm{ISI}}=1$ when $C_l\leq0$. For $C_l>0$,
\begin{align}
P_{o,l}^{\mathrm{ISI}}={}&\Prb(\psi\geq C_l)\nonumber\\
&+\E\left[\mathbf1_{\{\psi<C_l\}}
F_l\left(\frac{1}{\rho(C_l-\psi)}\right)\right].
\label{eq:residual}
\end{align}
The expectation is over the unordered normalized-shape law in \eqref{eq:dirichlet} and its independent phases.
\end{theorem}
\begin{proof}
When $\psi\geq C_l$, at least one required decoding margin is nonpositive, and outage occurs for every finite energy. Otherwise, \eqref{eq:joint_success} specifies an energy threshold. Energy ordering selects a shape independent of the ordered gain, as shown in Appendix~A. Conditioning on that shape, applying \eqref{eq:ordered_cdf}, and averaging over the two feasibility regions proves \eqref{eq:residual}.
\end{proof}

For completeness, define
\begin{equation}
H_l(v)=\begin{cases}
1,&\psi(v;D)\geq C_l,\\
F_l\big(1/[\rho(C_l-\psi(v;D))]\big),&\psi(v;D)<C_l.
\end{cases}
\end{equation}
A fully specified integral form of the exact expectation is
\begin{align}
P_{o,l}^{\mathrm{ISI}}={}&\frac{\Gamma(Mm)}{[\Gamma(m)]^M(2\pi)^M}
\int_{\Delta_{M-1}}\int_{[0,2\pi)^M}
H_l(v)\nonumber\\
&\times\prod_{b=1}^{M}p_b^{m-1}
\,d\boldsymbol\phi\,d\boldsymbol p,
\label{eq:shape_integral}
\end{align}
where $v_b=\sqrt{p_b}e^{\mathrm i\phi_b}$ and $d\boldsymbol p$ denotes integration over the first $M-1$ simplex coordinates. This representation is valid for arbitrary admissible $m$, $N_r$, and $K$ under the stated channel assumptions. General evaluation requires shape integration; a finite closed expression is obtained below for a specified two-tap specialization.

\subsection{Mean Normalized Sidelobe Power}
\begin{proposition}[Mean residual-ISI coefficient]
For the equal-scale independent antenna-tap model,
\begin{equation}
\E[\psi(D)]=\frac{2N_rm}{M(Mm+1)}
\sum_{q=1}^{Q}(K-qD).
\label{eq:mean_shape}
\end{equation}
\end{proposition}
\begin{proof}
For distinct Dirichlet coordinates, $\E[p_bp_c]=m/[M(Mm+1)]$ \cite{ng2011}. When the squared autocorrelation in \eqref{eq:shape} is expanded, phase expectations eliminate all cross products between distinct antenna-lag terms. At lag $qD$, $N_r(K-qD)$ diagonal terms remain. Summing these terms and accounting for both lag directions proves \eqref{eq:mean_shape}.
\end{proof}
For $m=1$ and $K=2$, \eqref{eq:mean_shape} reduces to $\E[\psi]=1/(2N_r+1)$. Thus, spatial averaging reduces normalized residual interference while the total mean channel energy may be held fixed. The mean alone does not determine outage, because the relevant feasibility probability depends on the distributional tail at $C_l$.

\subsection{Outage Floors and Strict-Margin Diversity}
Let $\psi_{\max}$ denote the essential supremum of the normalized sidelobe functional.
\begin{corollary}[High-SNR outage floor]
For $C_l>0$,
\begin{equation}
\lim_{\rho\to\infty}P_{o,l}^{\mathrm{ISI}}=
\Prb(\psi\geq C_l).
\label{eq:floor}
\end{equation}
If this probability is positive, the diversity order is zero. If $C_l>\psi_{\max}$, then
\begin{equation}
P_{o,l}^{\mathrm{ISI}}\sim
\frac{\binom Ll\E[(C_l-\psi)^{-l\nu}]}
{[\Gamma(\nu+1)]^l(\rho\theta)^{l\nu}},
\qquad d_l=l\nu.
\label{eq:isi_asymptotic}
\end{equation}
\end{corollary}
\begin{proof}
For every feasible fixed shape, the conditional energy threshold in \eqref{eq:residual} converges to zero. The conditional outage is bounded by one, so dominated convergence gives \eqref{eq:floor}. Under a strict positive margin $C_l-\psi_{\max}$, the small-argument ordered-CDF expansion applies uniformly over shapes. Averaging its leading term gives \eqref{eq:isi_asymptotic}.
\end{proof}
At $C_l=\psi_{\max}$, the inverse moment in \eqref{eq:isi_asymptotic} need not be finite. Therefore, zero floor does not by itself imply full ordered-energy diversity.

For two taps, put $A=\sum_r|v_r[0]|^2$. Cauchy--Schwarz gives
\begin{equation}
\psi=2\left|\sum_rv_r[1]v_r^*[0]\right|^2
\leq2A(1-A)\leq\frac12.
\label{eq:two_tap_bound}
\end{equation}
Hence $C_l>1/2$ ensures a strict margin for every two-tap multiantenna channel shape, irrespective of $N_r$. The critical boundary $C_l=1/2$ must instead be analyzed through the endpoint behavior of the shape law.

\subsection{Exact Two-Tap Rayleigh Shape Law}
The general expectation simplifies considerably for $K=2$, $D=1$, and $m=1$. This specialization still permits arbitrary receive-antenna count and user rank. Write $n=N_r$ and $p=n-1/2$.
\begin{theorem}[Two-tap normalized sidelobe distribution]
Under independent two-tap Rayleigh fading,
\begin{equation}
\begin{aligned}
2\psi&\sim\mathrm{Beta}(1,p),\\
f_\psi(z)&=2p(1-2z)^{p-1},\quad 0<z<1/2.
\end{aligned}
\label{eq:two_tap_shape_law}
\end{equation}
Thus, for $0<C_l<1/2$,
\begin{equation}
P_{o,l}^{\infty}=(1-2C_l)^p;
\label{eq:two_tap_floor}
\end{equation}
the floor is zero for $C_l\geq1/2$ and one for $C_l\leq0$. For every positive $C_l$,
\begin{align}
P_{o,l}^{\mathrm{ISI}}={}&P_{o,l}^{\infty}
+\int_0^{\min(C_l,1/2)}
 F_l\!\left(\frac{1}{\rho(C_l-z)}\right)\nonumber\\
&\hspace{24mm}\times 2p(1-2z)^{p-1}\,dz.
\label{eq:two_tap_scalar_integral}
\end{align}
\end{theorem}
\begin{proof}
Divide the channel vector into the two $n$-dimensional tap vectors. Their relative energies follow $\mathrm{Beta}(n,n)$, and their independent normalized squared inner product follows $\mathrm{Beta}(1,n-1)$ for $n>1$. The product representation of $\psi$ and its tail integral, derived in Appendix~B, give $\Prb(\psi\geq z)=(1-2z)^p$. The $n=1$ result follows from a uniform energy fraction. Differentiation proves \eqref{eq:two_tap_shape_law}; substitution in \eqref{eq:residual} proves \eqref{eq:two_tap_floor}--\eqref{eq:two_tap_scalar_integral}.
\end{proof}
The transformation $x=\sqrt{1-2z}$ gives a nonsingular evaluation form:
\begin{align}
P_{o,l}^{\mathrm{ISI}}={}&x_0^{2p}+2p\int_{x_0}^{1}x^{2p-1}
 F_l\!\left(\frac{1}{\rho(C_l-1/2+x^2/2)}\right)dx,\nonumber\\
x_0={}&\sqrt{\max(0,1-2C_l)}.
\label{eq:stable_integral}
\end{align}
At a zero denominator, the CDF is interpreted by its limit of one. This representation supports deterministic quadrature for the plotted two-tap Rayleigh cases. For $n=1$, the shape CDF reduces to $1-\sqrt{1-2z}$, as expected.

\subsection{Finite Critical-Boundary Outage With Receive Diversity}
At $C_l=1/2$, \eqref{eq:stable_integral} can be evaluated by a finite expansion. Set $\nu=2n$, $\alpha=1/(\rho\theta)$, and let $b_{r,k}$ be the coefficient of $u^k$ in $E_{\nu-1}(u)^r$, as in the interference-free expansion. For $r\geq1$, define
\begin{equation}
J_{p,k}(r,\alpha)=p(2\alpha)^k(2r\alpha)^{p-k}
\Gamma(k-p,2r\alpha).
\label{eq:J}
\end{equation}
For a strictly positive lower limit, the integral representation of the upper incomplete Gamma function remains convergent even when its first argument is negative \cite[Eq.~(8.2.2)]{dlmf}. Thus, $\Gamma(k-p,z)$ is well defined for $z>0$, including when $k-p<0$.

\begin{theorem}[Finite critical-boundary expression]
For $K=2$, $m=1$, $D=1$, and $C_l=1/2$, any rank $1\leq l\leq L$ has
\begin{align}
1-P_{o,l}^{\mathrm{ISI}}={}&-\sum_{q=l}^{L}\binom Lq
\sum_{v=0}^{q}\!{}'(-1)^v\binom qv\nonumber\\
&\times\sum_{k=0}^{r(\nu-1)} b_{r,k}J_{p,k}(r,\alpha),
\quad r=L-q+v,
\label{eq:critical}
\end{align}
where the primed sum excludes $r=0$.
\end{theorem}
\begin{proof}
Expand the ordered Gamma CDF as in \eqref{eq:finite_free}. Its $r=0$ contribution is one and cancels when forming survival probability. Each remaining term contains $u^ke^{-ru}$, with $u=2\alpha/x^2$. Since $x$ has density $2px^{2p-1}$ on $(0,1)$, its average is
\begin{equation}
2p\int_0^1 x^{2p-1}\left(\frac{2\alpha}{x^2}\right)^k
 e^{-2r\alpha/x^2}\,dx=J_{p,k}(r,\alpha).
\end{equation}
The substitution $t=2r\alpha/x^2$ establishes the identity and proves \eqref{eq:critical}.
\end{proof}
For $n=1$, $p=1/2$ and $b_{r,k}=\binom rk$. The negative half-order term can be evaluated through
\begin{equation}
\Gamma(-1/2,z)=2\left[z^{-1/2}e^{-z}
-\sqrt\pi\,\mathrm{erfc}(\sqrt z)\right].
\end{equation}
Other negative half-orders follow from the incomplete-Gamma recurrence \cite[Sec.~8.8]{dlmf}. Although finite, \eqref{eq:critical} is an alternating sum; \eqref{eq:stable_integral} supplies an independent stable check.

\begin{corollary}[Critical diversity with receive antennas]
For the same two-tap Rayleigh model,
\begin{equation}
P_{o,l}^{\mathrm{ISI}}\sim\left(\frac{2}{\rho}\right)^p
\E[G_l^{-p}],\qquad d_l=p=N_r-1/2.
\label{eq:critical_asymptotic}
\end{equation}
\end{corollary}
\begin{proof}
Condition on the ordered energy. The shape tail gives
\begin{equation}
P_{o,l}^{\mathrm{ISI}}=\E\!\left[
\min\left\{1,\left(\frac{2}{\rho G_l}\right)^p\right\}\right].
\label{eq:critical_energy_integral}
\end{equation}
Near zero, the ordered density is $O(g^{2nl-1})$. Since $p=n-1/2<2nl$, the inverse moment is finite. Multiplication by $\rho^p$ and dominated convergence establish \eqref{eq:critical_asymptotic}. Appendix~C gives a finite expression for the moment.
\end{proof}
The endpoint of the shape law, rather than the energy tail, limits the exponent. Increasing $N_r$ improves critical diversity, while increasing ordered rank changes its coefficient. For a single antenna, both ranks have diversity $1/2$; for two antennas, both have diversity $3/2$. These statements are specific to two-tap Rayleigh channels.

\begin{table}[t]\centering
\caption{Central-symbol SIC regimes for two-tap Rayleigh channels.}\label{tab:regimes}
\begin{tabular}{lll}\toprule
Margin & High-SNR floor & Diversity\\\midrule
$C_l\leq0$ & 1 & 0\\
$0<C_l<1/2$ & $(1-2C_l)^{N_r-1/2}$ & 0\\
$C_l=1/2$ & 0 & $N_r-1/2$\\
$C_l>1/2$ & 0 & $2lN_r$\\\bottomrule
\end{tabular}
\end{table}
Table~\ref{tab:regimes} summarizes how the same channel law produces certain outage, a floor, critical decay, or full ordered-energy diversity solely through the decoding margin.

\subsection{Two-User Power Allocation}
For two users, let $a_2=1-a_1$. Their margins are
\begin{align}
C_1&=a_1\left(1+\frac1{\tau_1}\right)-1,\\
C_2&=\min\left\{a_1\left(1+\frac1{\tau_1}\right)-1,
\frac{1-a_1}{\tau_2}\right\}.
\end{align}
\begin{proposition}[Stronger-user outage-minimizing split]
Under central-symbol SIC with fixed positive thresholds and a fixed channel law, the power split minimizing user-2 outage maximizes $C_2$. The unconstrained balancing split and its common margin are
\begin{equation}
a_{1,\mathrm b}=\frac{\tau_1(1+\tau_2)}
{\tau_1+\tau_2+\tau_1\tau_2},\qquad
C_{2,\mathrm b}=\frac1{\tau_1+\tau_2+\tau_1\tau_2}.
\label{eq:power_opt}
\end{equation}
Under the imposed ordering constraint $a_1\geq1/2$, the optimum is $a_1^\star=\max\{1/2,a_{1,\mathrm b}\}$.
\end{proposition}
\begin{proof}
The success event \eqref{eq:joint_success} expands monotonically as $C_2$ increases, for every realization and SNR. The first affine margin is increasing in $a_1$ and the second is decreasing. Their minimum is maximized at their intersection; solving for that intersection yields \eqref{eq:power_opt}. If it lies below $1/2$, the maximum over the permitted interval occurs at its lower endpoint.
\end{proof}
For $(\tau_1,\tau_2)=(1,1/2)$, $a_1^\star=3/4$ and $C_2=1/2$. This maximizes user-2 reliability at every SNR for the stated objective. A fairness objective involving both users, or power-dependent rate targets, constitutes a different optimization problem.

\subsection{Why User Outage Need Not Follow Channel Rank}
For two homogeneous users with a common positive margin $C_1=C_2=C$, selected shapes have the same marginal law and are independent of ordered energy. Since
\begin{equation}
F_1(t)=2F(t)-F(t)^2\geq F(t)^2=F_2(t),
\end{equation}
conditioning on the shape proves $P_{o,1}\geq P_{o,2}$. This is an ordering of probabilities, not a realization-wise ordering when the two physical shapes differ.

With unequal margins, this conclusion need not hold. The baseline split $(0.8,0.2)$ and thresholds $(1,0.5)$ give $(C_1,C_2)=(0.6,0.4)$. The first margin exceeds the two-tap support, whereas the second lies inside it. Thus user~1 has no ISI floor and user~2 has floor $0.2^{N_r-1/2}$. The outage curves can cross even though $G_1\leq G_2$ in every realization. The balanced split $(0.75,0.25)$ gives $C_1=C_2=0.5$ and restores the probability ordering. Optimizing user~2's margin must therefore be distinguished from optimizing fairness across users.

\subsection{Energy Ordering and Waveform-Level SIC}
For the same decoded layer, \eqref{eq:sinr} is increasing in $G/(G\psi+1/\rho)$. This effective reliability metric need not be monotonic in $G$ alone. Accordingly, the adopted ordering defines the power/SIC assignment, while the outage derivation tests each receiver's actual decoding events. SINR-dependent reordering would change the selected joint distribution and would require a separate analysis.

If all symbols of previously decoded layers are correctly reconstructed, their sidelobes can also be removed. At stage $j$, let $A_j=\sum_{i=j}^{L}a_i$. The ISI variance becomes $PA_jB_l$, and the joint energy threshold is
\begin{equation}
G_l\geq\frac1\rho\max_{j\leq l}
\frac{\tau_j}{a_j-\tau_j(I_j+A_j\psi_l)},
\label{eq:waveform_sic}
\end{equation}
provided every denominator is positive. This expression distinguishes full-waveform reconstruction from the central-symbol cancellation analyzed in \eqref{eq:residual}. Correct block reconstruction is an additional receiver assumption; the numerical results use central-symbol SIC throughout.

\section{Numerical Results}
Unless specified otherwise, $L=2$, $N_r=2$, $K=2$, $m=1$, $D=1$, $(a_1,a_2)=(0.8,0.2)$, and $(\tau_1,\tau_2)=(1,0.5)$. The expected unordered channel energy is one: $\Omega=1/(N_rK)$ and $\theta=1/(mN_rK)$. Users are sorted by energy in every realization, with each complete channel shape retained. Equal total mean energy isolates diversity and sidelobe averaging from a change in mean array gain. It is a normalization for this study, not a claim that each physical antenna has the same mean power when $N_r$ changes.
The horizontal axis is $\rho=P/\sigma^2$ except in the explicit equal-average-power comparison, where it is $\bar\rho=\bar P/\sigma^2$ and active-symbol SNR is $D\bar\rho$. Fixed-threshold comparisons isolate decoding reliability and do not hold net rate constant across $D$ or $K$.

\subsection{Sampled-ISI-Free Transmission and User Ordering}
\begin{figure}[t]\centering\includegraphics[width=\linewidth]{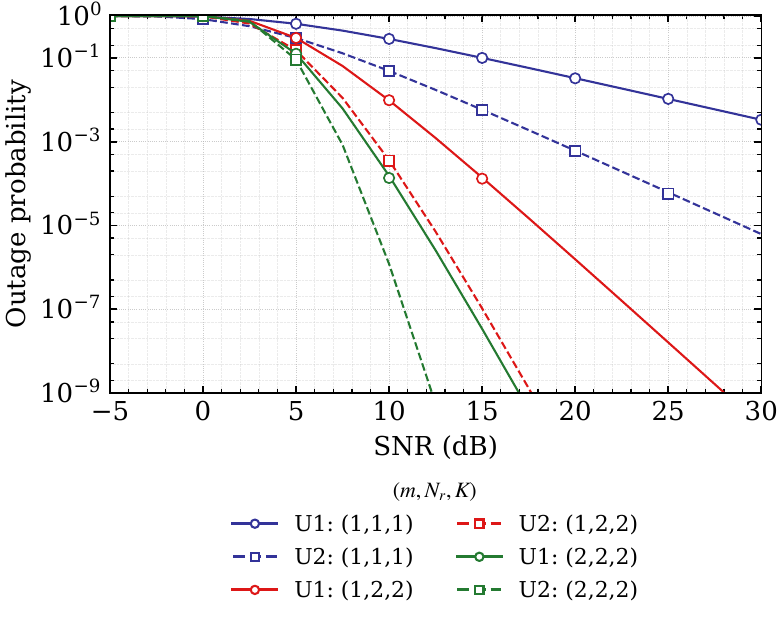}
\caption{Sampled-ISI-free outage for both users. Lines: exact expressions; symbols: direct-stage channel simulation. Total mean channel energy and thresholds are fixed.}\label{fig:free}\end{figure}
Figure~\ref{fig:free} compares spatial/temporal diversity and fading shape. The $K=1$ specialization is normalized spatial MRC. Increasing $mN_rK$ steepens the energy tail and gives diversity $lmN_rK$. Both ranks are included because user ordering and power assignment influence the observed finite-SNR gap. Suppressing ISI by larger spacing incurs a rate cost, which this fixed-threshold experiment intentionally separates from diversity.

\begin{figure}[t]\centering\includegraphics[width=\linewidth]{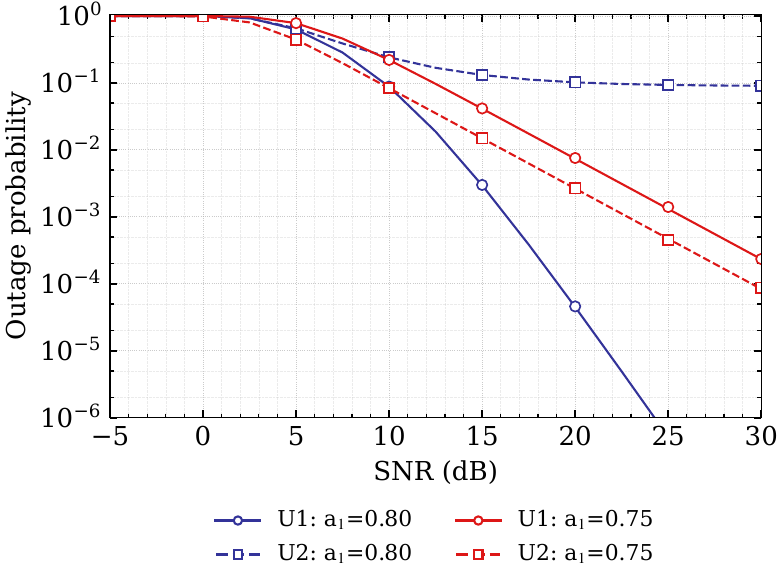}
\caption{Residual-ISI outage under baseline and balanced power splits. Deterministic two-tap integration or finite critical expression is compared with direct-stage simulation.}\label{fig:residual}\end{figure}
Figure~\ref{fig:residual} explains the rank reversal under the baseline. User~1 has margin 0.6 and strict-margin diversity 4. User~2 has margin 0.4 and floor $0.2^{3/2}\simeq0.08944$. Its larger ordered energy cannot remove shape-infeasible realizations. With $a_1=0.75$, both margins are 0.5, the floors disappear, and user~2 has smaller outage than user~1. Both ranks then have critical diversity $3/2$, rather than their ISI-free energy diversities 4 and 8.

\subsection{Spatial Averaging and Power-Allocation Tradeoff}
\begin{figure}[t]\centering\includegraphics[width=\linewidth]{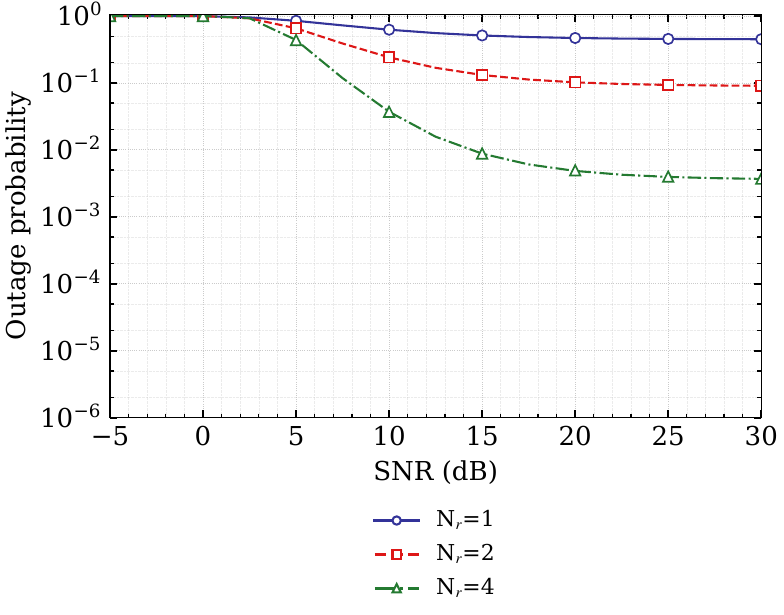}
\caption{Receive-antenna effect on user-2 outage with fixed total mean channel energy. Lines: deterministic two-tap expression; symbols: simulation.}\label{fig:antennas}\end{figure}
Figure~\ref{fig:antennas} isolates the effect of summing antenna autocorrelations. The shape mean decreases as $1/(2N_r+1)$, and its upper tail gives floors 0.44721, 0.08944, and 0.003578 for $N_r=1,2,4$, respectively. Additional antennas improve the normalized focusing quality under this independent-channel model; they do not eliminate a positive floor when the chosen margin remains below the support endpoint.

\begin{figure*}[t]\centering\includegraphics[width=.94\textwidth]{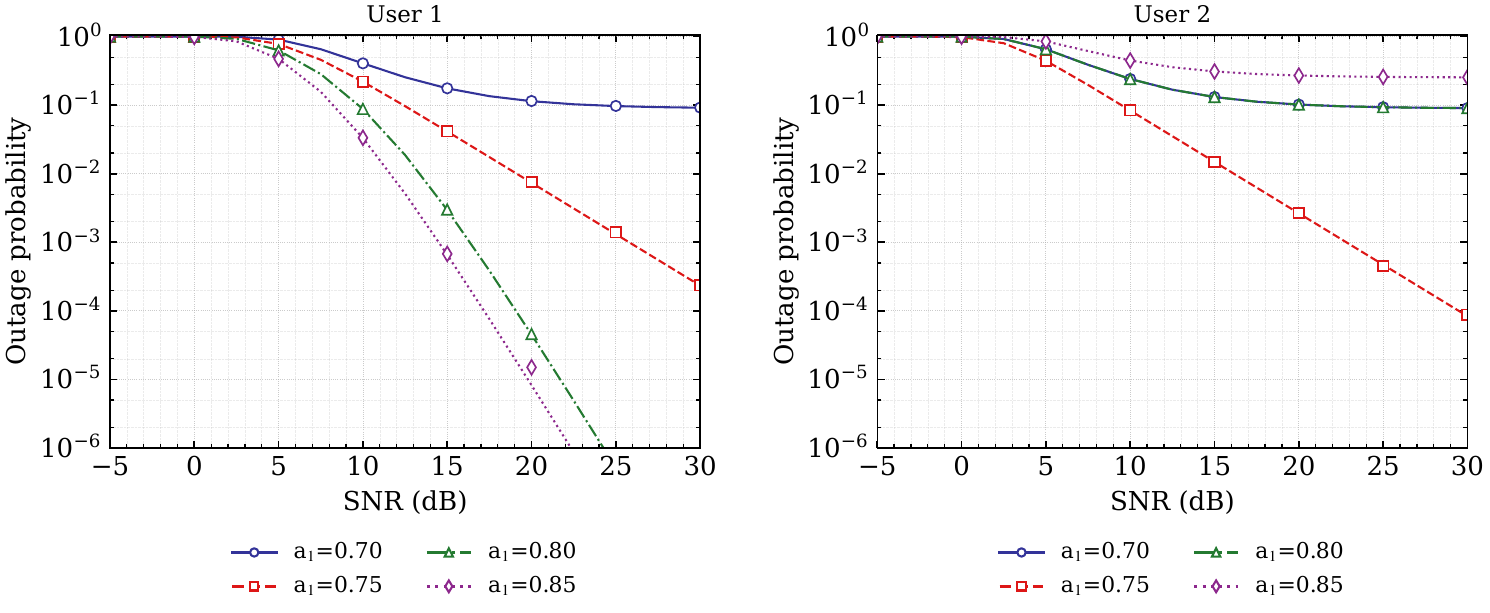}
\caption{Power allocation evaluated for both users under identical total power, channel statistics, and thresholds. Lines: deterministic or finite analytical expressions; symbols: simulation.}\label{fig:power}\end{figure*}
Figure~\ref{fig:power} displays the reliability tradeoff hidden by a stronger-user-only objective. For user~2, splits 0.70 and 0.80 have the same minimum margin 0.4, while 0.75 maximizes it at 0.5. These two nonoptimal user-2 curves therefore coincide, although user~1's margins differ. At 20~dB, changing $a_1$ from 0.80 to 0.75 reduces user-2 outage from 0.1020695 to 0.0026459, approximately 97.4\%. Simultaneously, user-1 outage rises from $4.4987\times10^{-5}$ to 0.0073787. The latter split improves the larger of the two outage probabilities at this operating point, but the user-2 optimization theorem does not establish a globally optimal fairness policy. Table~\ref{tab:validation} reports both receivers rather than attributing the gain to the entire system.

\begin{table*}[t]\centering
\caption{Both users at 20 dB: analytical expressions and independent direct-stage simulation.}\label{tab:validation}
\begin{tabular}{ccccc}\toprule
$a_1$ & User 1: analytical & User 1: simulation & User 2: analytical & User 2: simulation\\\midrule
0.70 & 0.114287 & 0.115036 & 0.102069 & 0.102018\\
0.75 & 0.00737865 & 0.007569 & 0.0026459 & 0.002673\\
0.80 & 4.49872e-05 & 4.6e-05 & 0.102069 & 0.102018\\
0.85 & 8.23428e-06 & 1.5e-05 & 0.270609 & 0.27044\\
\bottomrule\end{tabular}
\end{table*}

\subsection{Symbol Spacing and Critical Diversity}
\begin{figure}[t]\centering\includegraphics[width=\linewidth]{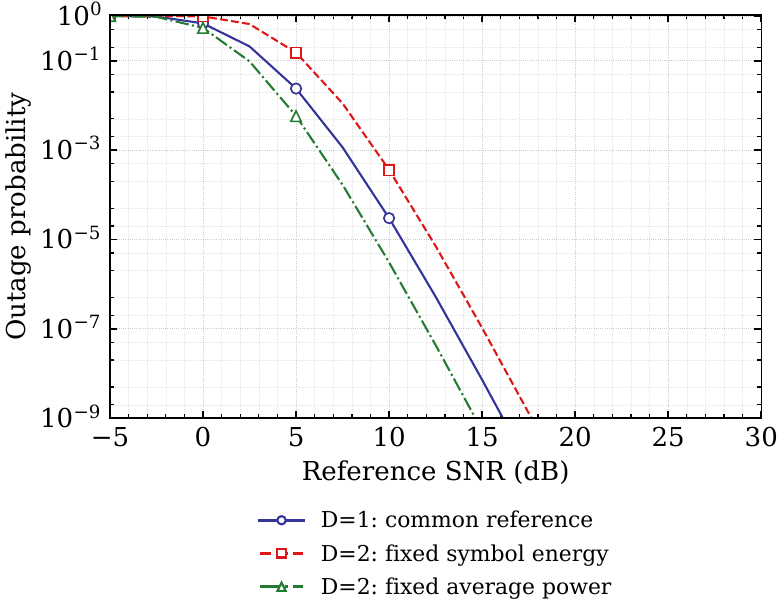}
\caption{User-2 spacing comparison at equal nominal net rates: $r_1=0.5$, $r_2=\log_2(1.5)/2$ bits/sample. Energy and average-power conventions are shown separately.}\label{fig:rate}\end{figure}
Figure~\ref{fig:rate} compares symbol spacings at equal nominal net rates using $\tau_j=2^{Dr_j}-1$. The corresponding thresholds are approximately $(0.4142,0.2247)$ for $D=1$ and $(1,0.5)$ for $D=2$. At $D=1$, the fixed-symbol-energy and fixed-average-power conventions coincide, yielding the common baseline curve. For the two-tap channels considered, increasing the spacing to $D=2$ eliminates sampled ISI but requires higher decoding thresholds to maintain the same nominal net rates. Under fixed active-symbol energy, this increase in spacing halves the average transmitted power. Under fixed average power, the active-symbol energy instead doubles. These comparisons distinguish the effect of ISI suppression from that of power normalization. Analytical predictions below the resolution of the available Monte Carlo sample size are shown without simulation markers.

\begin{figure}[t]\centering\includegraphics[width=\linewidth]{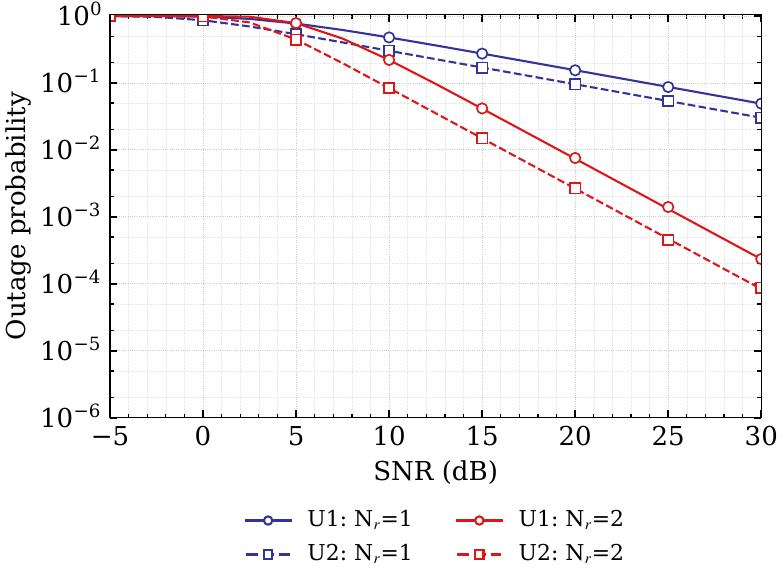}
\caption{Finite critical-boundary expression for both ranks and $N_r=1,2$. Symbols: simulation. The $N_r=1$ formula test uses $\theta=1$; the $N_r=2$ test uses unit total mean energy.}\label{fig:critical}\end{figure}
Figure~\ref{fig:critical} checks \eqref{eq:critical} independently against \eqref{eq:stable_integral} and simulation. The two ranks share diversity $N_r-1/2$ but have different coefficients. The single-antenna case uses mean energy two to preserve the explicit $\theta=1$ formula test; the two-antenna case uses mean energy one. This figure verifies two endpoint laws rather than claiming an equal-energy antenna gain between its two groups.

\subsection{General Taps, Fading Severity, and Cancellation Convention}
\begin{figure}[t]\centering\includegraphics[width=\linewidth]{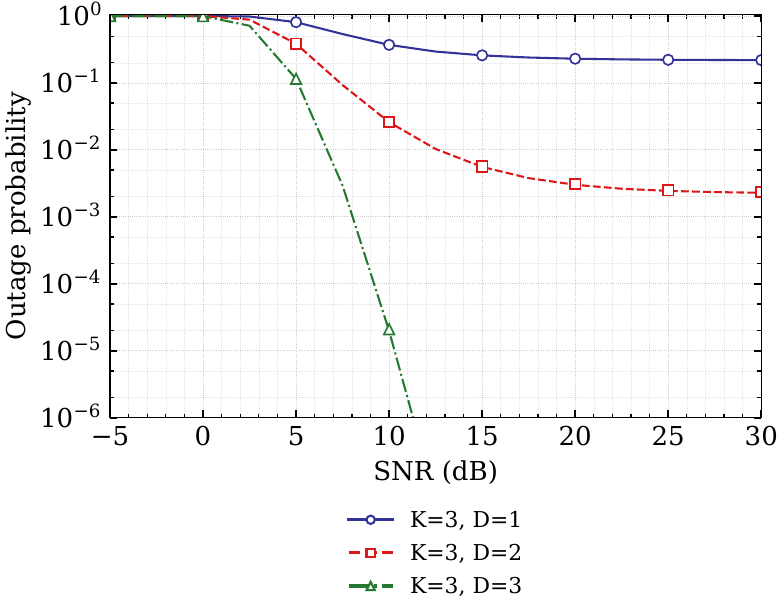}
\caption{Three-tap user-2 outage for $D=1,2,3$. General residual curves evaluate the exact expectation by randomized QMC; $D=3$ uses the ISI-free expression. Symbols: simulation.}\label{fig:multitap}\end{figure}
Figure~\ref{fig:multitap} extends the validation beyond two taps and tests intermediate spacing. For $K=3$, $D=2$ samples only lag two, while $D=3$ excludes all noncentral coefficients. The corresponding reduction in residual interference is observed with identical thresholds and active-symbol energy. This is a reliability comparison; the three spacings carry different nominal net rates.

\begin{figure}[t]\centering\includegraphics[width=\linewidth]{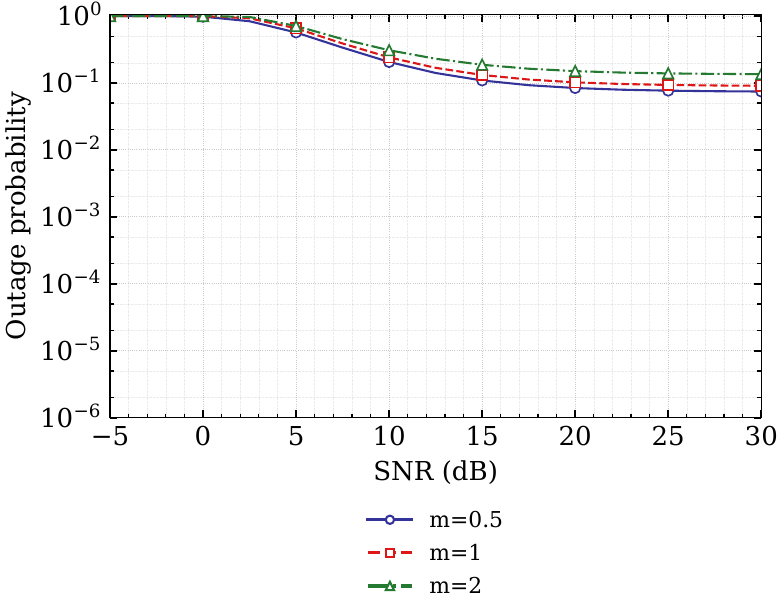}
\caption{Non-Rayleigh residual-ISI comparison with $m=0.5,1,2$. The $m=1$ curve uses deterministic quadrature; other curves evaluate the exact shape expectation by randomized QMC. Symbols: simulation.}\label{fig:fading}\end{figure}
Figure~\ref{fig:fading} demonstrates that increasing $m$ is not necessarily beneficial under residual ISI. At fixed mean energy, larger $m$ concentrates tap magnitudes but does not eliminate random relative phases. It changes both the energy distribution and the sidelobe-shape distribution, so the latter's infeasible tail can offset the improved energy concentration. An interference-free conclusion about fading severity should therefore not be extrapolated to the ISI-limited regime.

\begin{figure}[t]\centering\includegraphics[width=\linewidth]{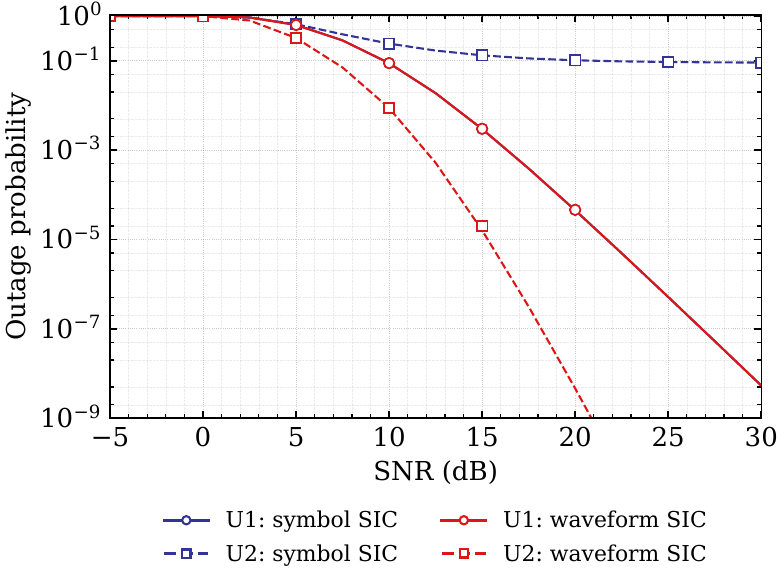}
\caption{Central-symbol SIC and ideal full-waveform cancellation under the baseline split. User-1 curves coincide. Lines: two-tap shape integration; symbols: direct-stage simulation.}\label{fig:cancellation}\end{figure}
Figure~\ref{fig:cancellation} isolates the cancellation assumption. User~1 removes no preceding layer, so its curves coincide. For user~2, ideal reconstruction of the first layer's entire sequence changes the own-layer ISI weight from one to $a_2$. With the baseline split, both stage margins are then strictly positive over the two-tap shape support, removing the floor and restoring ordered-energy diversity 8. This is an ideal receiver benchmark requiring correct sequence reconstruction, not a prediction of practical block decoding or cancellation-error behavior.




\section{Conclusion}
This paper developed ordered-user outage expressions for downlink NOMA with receive diversity with normalized receiver-side TR filtering. Sampled-ISI-free operation leads to Gamma order-statistic outage and diversity $lmN_rK$. Residual ISI is incorporated through a shape-conditioned framework that preserves the dependence between useful energy and dimensional sidelobes. For two-tap Rayleigh channels, the normalized interference has a scaled beta law, giving a scalar outage integral, closed floors, a finite critical-boundary expression, and critical diversity $N_r-1/2$. Both-user comparisons establish why energy rank does not universally order outage and expose the tradeoff in stronger-user power optimization. Direct-stage simulations and independent numerical checks support the derived threshold-event analysis under explicitly stated rate and power conventions.

\appendices
\section{Gamma--Dirichlet Factorization and Ordered-Shape Independence}
Flatten the $M$ independent powers into $X_1,\ldots,X_M$. Their joint density is
\begin{equation}
f_{\boldsymbol X}(\boldsymbol x)=
\frac{e^{-\sum_bx_b/\theta}}{[\Gamma(m)]^M\theta^{Mm}}
\prod_{b=1}^{M}x_b^{m-1}.
\end{equation}
Apply $g=\sum_bx_b$, $p_b=x_b/g$ for $b<M$, and $p_M=1-\sum_{b<M}p_b$. The Jacobian is $g^{M-1}$. Thus,
\begin{align}
f_{G,\boldsymbol p}(g,\boldsymbol p)
={}&\frac{g^{Mm-1}e^{-g/\theta}}{\Gamma(Mm)\theta^{Mm}}
\frac{\Gamma(Mm)}{[\Gamma(m)]^M}\nonumber\\
&\times\prod_{b=1}^{M}p_b^{m-1}.
\end{align}
The two factors are the Gamma radial density and Dirichlet proportion density, respectively \cite{ng2011}. Independent uniform phases complete the independence of energy and normalized complex shape. For $M=1$, the normalized power is identically one and the simplex distribution is interpreted as a point mass.

Let $V_u$ denote the unordered shape of user $u$ and $\pi$ the permutation determined by all energies. Conditional on the complete energy vector, $\pi$ is deterministic and the $V_u$ retain their identical independent law. For any shape event $\mathcal A$,
\begin{equation}
\Prb(V_{\pi(l)}\in\mathcal A\mid\widetilde G_1,\ldots,\widetilde G_L)
=\Prb(V_1\in\mathcal A).
\end{equation}
Therefore, the selected shape is independent of the ordered energy vector and has the unordered shape distribution. This does not imply independence among the ordered energies themselves.

\section{Derivation of the Two-Tap Rayleigh Sidelobe Law}
Let $\boldsymbol h_0,\boldsymbol h_1\in\mathbb C^n$ be the two independent isotropic complex-Gaussian tap vectors. Their normalized energy fraction is
\begin{equation}
A=\frac{\|\boldsymbol h_0\|^2}{\|\boldsymbol h_0\|^2+\|\boldsymbol h_1\|^2}
\sim\mathrm{Beta}(n,n),
\end{equation}
independent of the total energy. Their normalized directions are also independent of their energies. For $n>1$, unitary rotation maps the first direction to the first coordinate axis; the squared first coordinate of the other uniform complex-sphere direction is $T\sim\mathrm{Beta}(1,n-1)$. Hence
\begin{equation}
\psi=2A(1-A)T,
\end{equation}
with independent $A$ and $T$. For $0<c<1/2$, conditioning on $A$ gives
\begin{equation}
\Prb(\psi\geq c)=\frac1{\mathrm B(n,n)}
\int_{a_-}^{a_+}\left[a(1-a)-c/2\right]^{n-1}da,
\end{equation}
where $a_\pm=(1\pm\sqrt{1-2c})/2$. Set $y=2a-1$. The integration range becomes $|y|\leq\sqrt{1-2c}$, and the integrand is proportional to $(1-2c-y^2)^{n-1}$. Rescaling $y$ by $\sqrt{1-2c}$ shows that the integral equals its value at $c=0$ times $(1-2c)^{n-1/2}$. Its value at zero is one. For $n=1$, $T=1$ and $A$ is uniform; the same tail follows directly. This proves the shape law and its independence from ordered energy.

\section{Finite Critical-Boundary Inverse Moment}
For integer aggregate shape $\nu=2n$ and $p=n-1/2$, let
\begin{equation}
\kappa_l=\frac{L!}{(l-1)!(L-l)!}.
\end{equation}
Expand $F^{l-1}(1-F)^{L-l}$ in \eqref{eq:ordered_pdf}, using $1-F(\theta u)=e^{-u}E_{\nu-1}(u)$. If $R=L-l+w$, direct integration gives
\begin{align}
\E[G_l^{-p}]={}&\frac{\kappa_l\theta^{-p}}{\Gamma(\nu)}
\sum_{w=0}^{l-1}(-1)^w\binom{l-1}{w}\nonumber\\
&\times\sum_{k=0}^{R(\nu-1)}
b_{R,k}\frac{\Gamma(\nu+k-p)}{(R+1)^{\nu+k-p}}.
\label{eq:finite_inverse_moment}
\end{align}
Here $b_{0,0}=1$, and every Gamma-function argument is positive. The expression follows from the ordinary Gamma integral after collecting $u^{\nu+k-p-1}e^{-(R+1)u}$. It supplies an explicit coefficient for \eqref{eq:critical_asymptotic} and can be checked against integration of $g^{-p}f_l(g)$.

\section{Single-Tap Receiver Specialisation}
For $K=1$ and $D=1$, $g_{l,r}=h_{l,r}^*/\sqrt{G_l}$ and
\begin{equation}
z_l[t]=\sqrt{PG_l}\sum_i\sqrt{a_i}x_i[t]
+\frac{\sum_rh_{l,r}^*w_{l,r}[t]}{\sqrt{G_l}}.
\end{equation}
This is normaltized spatial MRC, with aggregate shape $mN_r$ and no temporal sidelobes. Hence the outage expressions specialize continuously to frequency-flat NOMA with receive diversity \cite{aldababsa2018,simon2005}.

\bibliographystyle{IEEEtran}\bibliography{references}
\end{document}